\documentclass[10pt,conference]{IEEEtran}
\IEEEoverridecommandlockouts 
\IfFileExists{blkarray.sty}{\usepackage{blkarray}}{}                                      
\usepackage{graphicx}                                      
\usepackage{amsmath}
\usepackage{amssymb}
\usepackage{amsfonts}
\usepackage{amsthm}
\usepackage[mathcal]{eucal}
\usepackage{mathrsfs}
\usepackage{booktabs}
\usepackage{enumerate}
\IfFileExists{multirow.sty}{\usepackage{multirow}}{\newcommand{\multirow}[3]{\smash{\lower1.4ex\hbox{##3}}}}
\usepackage[subrefformat=parens,farskip=0pt,justification=centering]{subfig}
\usepackage{color}
\usepackage{cite}                                          
\IfFileExists{comment.sty}{\usepackage{comment}}{}                                       
\usepackage{soul}                                          
\soulregister\cite7
\soulregister\ref7
\soulregister\pageref7
\usepackage{etoolbox}                                      
\usepackage{url}
\IfFileExists{nth.sty}{\usepackage{nth}}{}                                           
\usepackage{bm}                                            
\usepackage{courier}
\usepackage{balance}
\IfFileExists{threeparttable.sty}{\usepackage{threeparttable}}{}
\usepackage{xcolor,colortbl}
\usepackage{footnote}
\usepackage{listings}
\usepackage{setspace}                                      
\usepackage[inline]{enumitem}
\usepackage{verbatim}
\usepackage[bookmarks=false]{hyperref}
\hypersetup{
    colorlinks = true,
    citecolor  = blue,
    linkcolor  = blue,
    urlcolor   = blue,
}
\usepackage{tikz}
\usetikzlibrary{patterns,snakes}
\usetikzlibrary{positioning,calc,fit,decorations.pathmorphing,shapes.geometric, shapes.gates.logic.US, calc}
\usetikzlibrary{arrows,decorations.markings,shapes,shapes.arrows}
\IfFileExists{tikzlibraryarrows.meta.code.tex}{\usetikzlibrary{arrows.meta}}{}
\usetikzlibrary{decorations,decorations.pathreplacing}
\usetikzlibrary{backgrounds}
\usepackage{filecontents}                                  
\IfFileExists{pgfplots.sty}{%
  \usepackage{pgfplots}%
  \usepackage{pgfplotstable}%
  \usepgfplotslibrary{groupplots}%
  \pgfplotsset{compat=newest}%
}{}
\usepackage{scalefnt}
\usepackage{caption}
\usepackage{pifont}                                        
\IfFileExists{cleveref.sty}{%
  \usepackage{cleveref}%
  \crefname{algocf}{algorithm}{algorithms}%
  \Crefformat{figure}{Fig.~##2##1##3}%
  \Crefname{subfigure}{Fig.}{Figs.}%
  \Crefname{figure}{Fig.}{Figs.}%
  \Crefformat{table}{TABLE~##2##1##3}%
}{}
\usepackage[figuresright]{rotating}

\iffalse
\usepackage{algorithm}
\usepackage{algpseudocode}                                 
\algrenewcommand\textproc{\texttt}
\makeatletter
\let\OldStatex\Statex
\renewcommand{\Statex}[1][3]{%
  \setlength\@tempdima{\algorithmicindent}%
  \OldStatex\hskip\dimexpr#1\@tempdima\relax
}
\makeatother
\else
\IfFileExists{algorithm2e.sty}{\usepackage[linesnumbered,ruled,vlined]{algorithm2e}}{}
\fi

\definecolor{CUHKorange}{RGB}{244,106,18} 
\definecolor{CUHKblue}{RGB}{0,111,190}    
\definecolor{CUHKgreen}{RGB}{0,127,128}   
\definecolor{CUHKred}{RGB}{228,46,36}     
\definecolor{CUHKyellow}{RGB}{198,148,34} 
\definecolor{CUHKdark}{RGB}{114,44,114}   
\definecolor{CUHKmiddle}{RGB}{144,44,144} 
\definecolor{CUHKlight}{RGB}{167,44,167} 
\definecolor{CUHKpurple}{RGB}{117,15,109}
\definecolor{CUHKgold}{RGB}{221,163,0}
\definecolor{CUHKribbon}{RGB}{244,223,176}
\definecolor{CUHKblack}{RGB}{34,24,21}

\renewcommand{\bf}[1]{\textbf{#1}}
\renewcommand{\tt}[1]{\texttt{#1}}

\IfFileExists{tcolorbox.sty}{%
  \usepackage{tcolorbox}%
  \tcbuselibrary{skins,breakable}%
      {\endtcolorbox}%
      {\endtcolorbox}%
}{}

\usepackage[top=0.78in,bottom=0.86in,left=0.62in,right=0.62in]{geometry}
\iftrue
\newcommand{\subparagraph}{}
\usepackage{titlesec}
\titlespacing*{\section}{0pt}{1.8ex plus .2ex minus .2ex}{0.4ex plus .2ex}
\titlespacing*{\subsection}{0pt}{1.0ex plus .2ex minus .2ex}{0.2ex plus .2ex}
\fi

\IfFileExists{cleveref.sty}{%
  \crefname{mytheorem}{Theorem}{Theorems}%
  \crefname{mylemma}{Lemma}{Lemmas}%
  \crefname{myclaim}{Claim}{Claims}%
  \crefname{myproperty}{Property}{Properties}%
  \crefname{mycorollary}{Corollary}{Corollaries}%
}{}

\RequirePackage[normalem]{ulem} 
\RequirePackage{color}\definecolor{RED}{rgb}{1,0,0}\definecolor{BLUE}{rgb}{0,0,1} 

\newcommand{\revise}[1]{#1}

\usepackage{times}
\usepackage{listings}
\usepackage{balance}
\IfFileExists{pgfplotstable.sty}{\usepackage{pgfplotstable}}{}
\IfFileExists{pgfplots.sty}{\usepgfplotslibrary{colorbrewer}\usepgfplotslibrary{statistics}}{}
\graphicspath{{./figs/}{./fig/}}

\newif\ifrev
\revtrue
\ifrev
  \newcommand{\bei}[1]{{\color{red} [Bei: #1]}} 
\else
  \newcommand{\bei}[1]{}
\fi

\definecolor{myorange}{RGB}{238,97,42}  %
\definecolor{myblue}{RGB}{178,179,249}  
\definecolor{mygrey}{RGB}{166,166,166}  %
\definecolor{mygreen}{RGB}{180,210,36}  
\definecolor{myred}{RGB}{238,0,0}       
\definecolor{myyellow}{RGB}{198,148,34} 
\definecolor{mydark}{RGB}{114,44,114}   
\definecolor{mymiddle}{RGB}{144,44,144} 
\definecolor{mylight}{RGB}{167,44,167}  
\definecolor{myblue1}{RGB}{137,157,192}  
\definecolor{mygreen1}{RGB}{69,137,148}  

\definecolor{blockblue}{HTML}{6E9ECE}
\definecolor{blockyellow}{HTML}{EFDBB9}
\definecolor{blockgreen}{HTML}{269464}
\definecolor{blockorange}{HTML}{CC5618}
\definecolor{blockgray}{HTML}{A19897}
\definecolor{blockred}{HTML}{E6928F}
\definecolor{blockpurple}{HTML}{A264A2}
\definecolor{blockbrown}{HTML}{84574d}
\definecolor{lineorange}{HTML}{CC5618}
\definecolor{linegreen}{HTML}{269464}
\definecolor{lineblue}{HTML}{2466A2}
\definecolor{linepurple}{HTML}{7d4195}
\definecolor{mypink}{RGB}{255,136,132} 
\definecolor{mydarkblue}{RGB}{40,120,181}    

\begin{document}

\title{
Physics-Grounded Graph Agents for Coordinated DRC Closure
}

\author{
    Zihao Zeng$^{1,2}$,
    Xiaoyang Du$^{1,2}$,
    Haiyang Liu$^{1,2}$,
    Qing He$^{1,2}$
    Yuyang Ye$^{3, \dag}$\\
    \thanks{
        $^{\dag}$Corresponding author. This paper has been accepted by DATE 2027.
    }
$^1$ Tongji University \quad
$^2$ Phlexing Technology Co., Ltd.\quad
$^3$ CUHK \quad
}

\maketitle
\thispagestyle{plain}
\pagestyle{plain}

\begin{abstract}
Design rule check (DRC) closure remains challenging because residual violations after routing often span physically coupled regions, where independent repairs may conflict through geometry, connectivity, and routing resources.
Existing agentic DRC methods provide limited support for cross-region dependency modeling, coordinated action selection, and reuse of verified repair experience.
We propose Physics-Grounded Graph Agents for Coordinated DRC Closure, a multi-agent framework built on three graph-guided components.
\textit{Graph State} constructs an agent dependency graph to capture physical coupling and define collaboration scopes.
\textit{Graph Experience} retrieves context-aware knowledge from verification-grounded successful and failed repairs.
\textit{Graph Action} builds a candidate compatibility graph and selects feasible joint repair bundles under physical constraints\revise{, followed by full-layout joint verification before commitment}.
A Region Repair Engine combines LLM-based symbolic planning with deterministic geometric execution to produce tool-verifiable repairs.
Experiments on the DAC26 DRC Benchmark\revise{~\cite{dac26drcbenchmark}} show \revise{91.0\% design rule violation (DRV)} reduction while preserving connectivity, demonstrating reliable DRC closure.
Code and data are available at
\url{https://github.com/RainsunYe/DRC-Agent}.
\end{abstract}
\section{Introduction}
\label{sec:introduction}

Design rule check (DRC) closure remains a critical bottleneck in post-route physical design~\cite{kim2024drc}.
Even after detailed routing, residual design rule violations (DRVs) may still remain due to
complex geometric interactions and late-stage design changes, requiring \revise{engineering change order (ECO)}-based repair
with iterative physical-design verification~\cite{evodrc,postedabench,tsai2024eco}.
At the block level, residual DRVs are often distributed across multiple physically coupled
regions, where repairs may interact through shared nets, common physical objects, or
limited routing resources~\cite{kahng2024drv}.
Therefore, DRC closure is no longer a collection of independent geometric fixes,
but requires coordinated decisions across repair regions.

Recent LLM-based agents have shown promising capability for automated DRC repair.
DRC-Aid performs tool-in-the-loop local repair using constrained geometric actions and DRC/\revise{layout-versus-schematic (LVS)} feedback~\cite{drcaid}.
EvoDRC extends agentic DRC repair to block-level layouts through region decomposition and repair-skill evolution~\cite{evodrc}.
However, PostEDA-Bench shows that complex DRC reasoning remains challenging for current agents~\cite{postedabench}.
Beyond \revise{electronic design automation (EDA)}, Graph-of-Agents demonstrates that graph structures can organize collaboration among multiple LLM agents~\cite{goa}.
Recent structure-aware \revise{retrieval-augmented generation (RAG)} methods also show the benefit of explicitly modeling relations among retrieved knowledge~\cite{discorag,kg2rag}.
These works provide useful foundations for tool-in-the-loop repair, graph-based agent collaboration, and structured experience reuse~\cite{10.1109/TCAD.2024.3383347}.

\begin{figure}
    \centering
    \includegraphics[width=.9\linewidth]{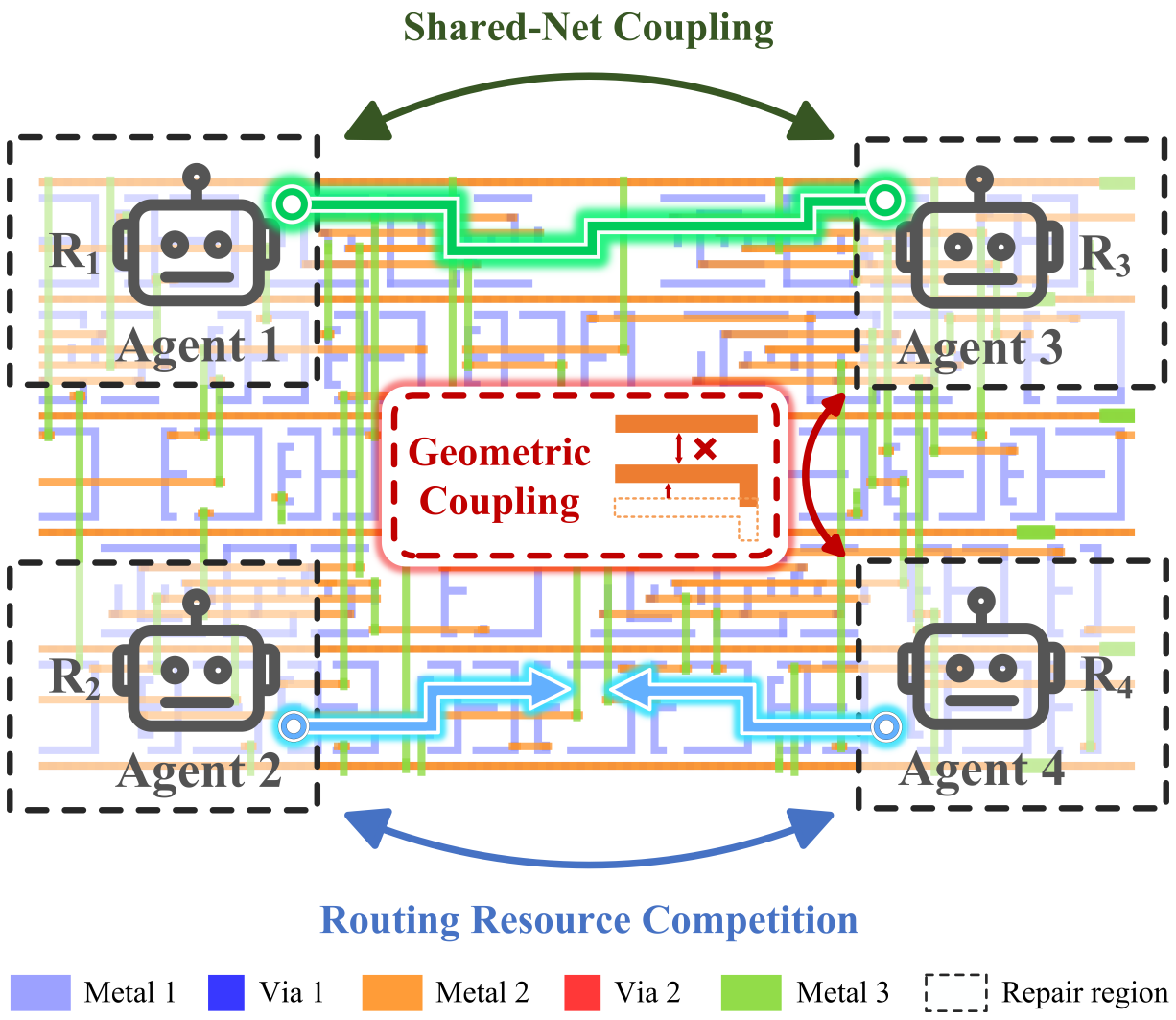}
    \caption{Cross-region physical coupling in block-level DRC repair.
    Repair regions may interact through geometric coupling, shared-net coupling, and routing-resource competition.}
    \label{fig:intro}
\end{figure}

However, treating repair regions as independent local tasks leaves three
challenges for multi-region DRC closure.
First, repair agents lack a physical dependency-aware representation of the repair
state.
As illustrated in Fig.~\ref{fig:intro}, repair regions are coupled through geometric
interactions, shared-net connectivity, and routing-resource competition, which determine
collaboration scopes and cross-region impacts.
Second, \revise{in both conventional local ECO techniques and existing agentic repair frameworks such as DRC-Aid~\cite{drcaid} and EvoDRC~\cite{evodrc}, locally} generated repair candidates cannot guarantee global feasibility,
as their combination may introduce conflicts due to overlapping modifications, shared
physical objects, or limited routing resources.
Third, existing agents lack context-aware reuse of repair experience, since the
effectiveness of previous repairs depends on physical context, neighboring regions,
selected actions, and verification outcomes.
Such structured relations among repair states, actions, and outcomes cannot be captured
by isolated skills or unstructured repair memories~\cite{drcaid,evodrc}.

\begin{figure*}[t]
    \centering
    \includegraphics[width=0.95\linewidth]{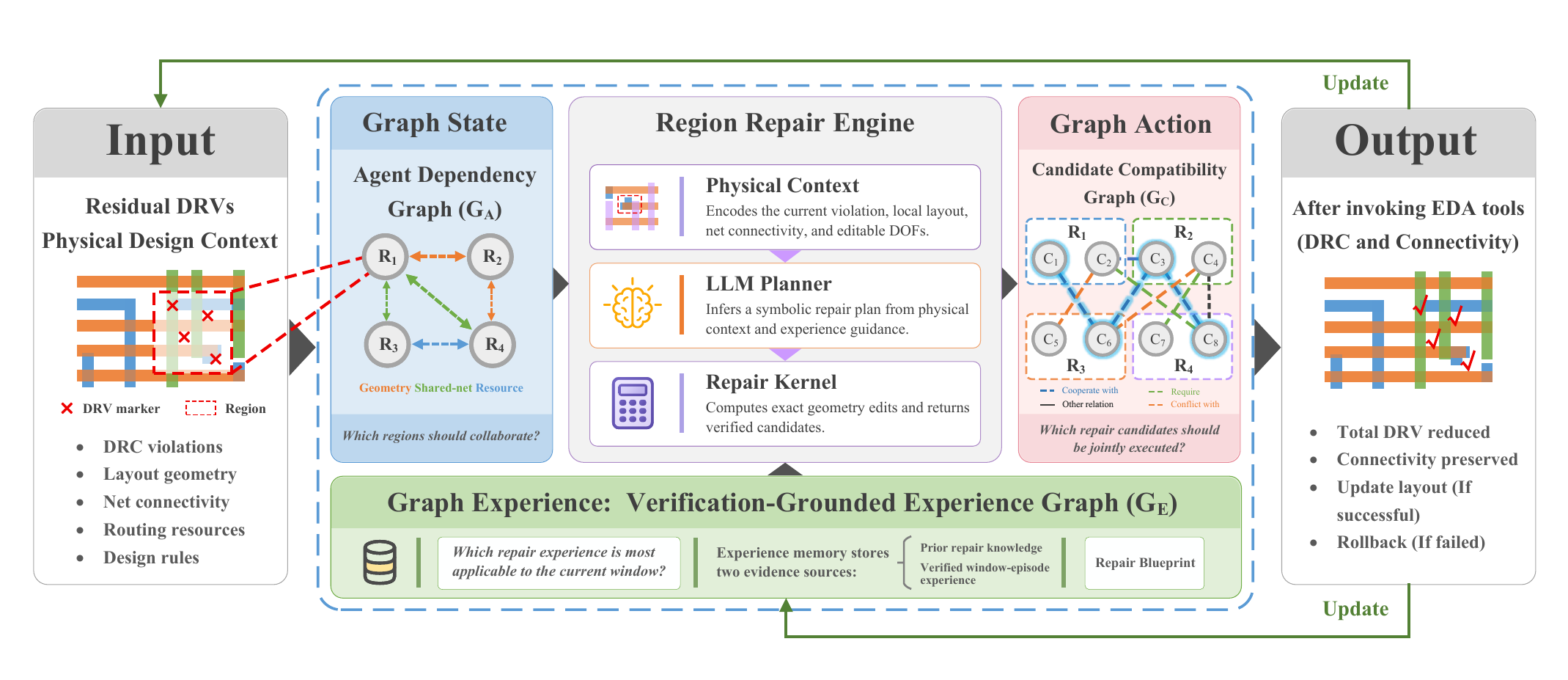}
    \caption{Overall architecture of Graph Agents. Graph State identifies physically coupled repair regions, Graph Experience provides
context-aware repair guidance, the Region Repair Engine generates executable repair candidates, and Graph Action selects a
jointly feasible repair bundle for tool verification.}
    \label{fig:arch}
\end{figure*}

Based on these observations, we propose a physics-grounded graph-agent framework for
coordinated DRC closure.
As shown in Fig.~\ref{fig:arch}, the framework \revise{integrates} three graph-guided components
with a tool-integrated \textit{Region Repair Engine} \revise{that combines LLM-based symbolic planning with deterministic geometric execution to produce verified candidates}.
\revise{Specifically, \textit{Graph State} builds an agent dependency graph $G_A$ capturing geometric, shared-net, and routing-resource coupling to scope agent collaboration. \textit{Graph Experience} maintains a verification-grounded repair experience graph $G_E$ for context-aware guidance. \textit{Graph Action} constructs a candidate compatibility graph $G_C$ to select mutually compatible bundles and validates each selected bundle through joint full-layout DRC and connectivity verification before commitment, guaranteeing the global feasibility of every accepted update.}
Verification outcomes are fed back to update the layout state and experience memory in a closed loop.

Our main contributions are summarized as follows.
\begin{itemize}
\item \revise{We propose a physics-grounded graph-agent framework for block-level DRC closure that coordinates repair agents via physical dependencies rather than independent local fixes.}
\item \revise{We introduce \textit{Graph State}, which builds an agent dependency graph $G_A$ to model cross-region physical coupling and form bounded collaboration subgraphs.}
\item \revise{We develop \textit{Graph Experience}, which organizes verified successful and failed repairs in $G_E$ for applicability-aware retrieval across evolving layout contexts.}
\item \revise{We propose \textit{Graph Action}, which models candidate interactions via $G_C$ and pairs constrained bundle selection with full-layout joint EDA verification to guarantee the global feasibility of committed repairs.}
\end{itemize}
\section{Preliminary}

\subsection{Post-Route DRC Repair and Verification}
Post-route DRC repair modifies physical layout geometry after detailed routing to remove residual violations while preserving circuit connectivity\revise{, rather than merely detecting offending locations.}
A reported DRV describes \revise{a violated} geometric relation rather than specifying how the layout should be changed. Depending on the rule and local context, repair may require shifting or resizing a metal segment, adjusting an endpoint, modifying via enclosure, moving a via, or \revise{adding} a local detour. \revise{Because nearby wires, vias, pins, and routing tracks restrict available geometric freedom, the same edit can succeed in one neighborhood and fail in another~\cite{drcaid,evodrc}.}

Consequently, repair validity cannot be determined only from the disappearance of the target marker. A local edit may remove the intended violation while \revise{creating} a new spacing violation nearby, or alter the metal--via topology and break connectivity. Post-route repair therefore \revise{requires a verification-in-the-loop flow in which candidate edits are applied to a layout copy and checked by DRC and connectivity tools, which serve as the final physical oracle~\cite{drcaid,evodrc}. This setting motivates separating symbolic repair planning,} deterministic geometric realization, and tool-verified candidate selection.

\section{Method}

\subsection{Architecture}

Fig.~\ref{fig:arch} presents the overall workflow of DRC Agent. Given residual DRVs and the physical-design context, including layout geometry, connectivity, routing resources, and design rules, Graph State first constructs a dynamic agent dependency graph $G_A$ whose nodes are repair regions and whose heterogeneous edges capture geometric interaction, shared-net coupling, and routing-resource competition. \revise{Strongly coupled regions are partitioned into bounded planning subgraphs, also referred to as planning windows, restricting collaboration to physically relevant neighborhoods.}

For each active \revise{planning subgraph}, Graph Experience retrieves applicable prior knowledge and tool-verified repair episodes from $G_E$ into a \revise{structured} repair blueprint. Supplied with this blueprint, neighboring constraints, and local physical context including editable repair degrees of freedom (DOFs), the Region Repair Engine separates LLM-based symbolic planning from deterministic geometry solving and returns candidates that pass \revise{isolated full-layout EDA} verification. Graph Action then builds a candidate compatibility graph $G_C$ encoding conflicts, dependencies, shared objects, and resource competition, and uses a \revise{constraint programming satisfiability (CP-SAT)} coordinator to select a \revise{mutually} compatible bundle. \revise{Every selected bundle is then applied to a full-layout copy and jointly verified by KLayout~\cite{klayout0301} DRC and connectivity checks before commitment, guaranteeing the global feasibility of every accepted update.} Thus, $G_A$, $G_E$, and $G_C$ answer three complementary questions: which regions should collaborate, which experience is applicable, and which candidates can be jointly executed. A verified \revise{commit} updates the layout, $G_A$, and $G_E$. Otherwise, the layout is rolled back and the failure is stored as negative evidence.

\subsection{Graph State}
\label{sec:graph_state}

\begin{figure}[t]
    \centering
    \includegraphics[width=0.95\linewidth]{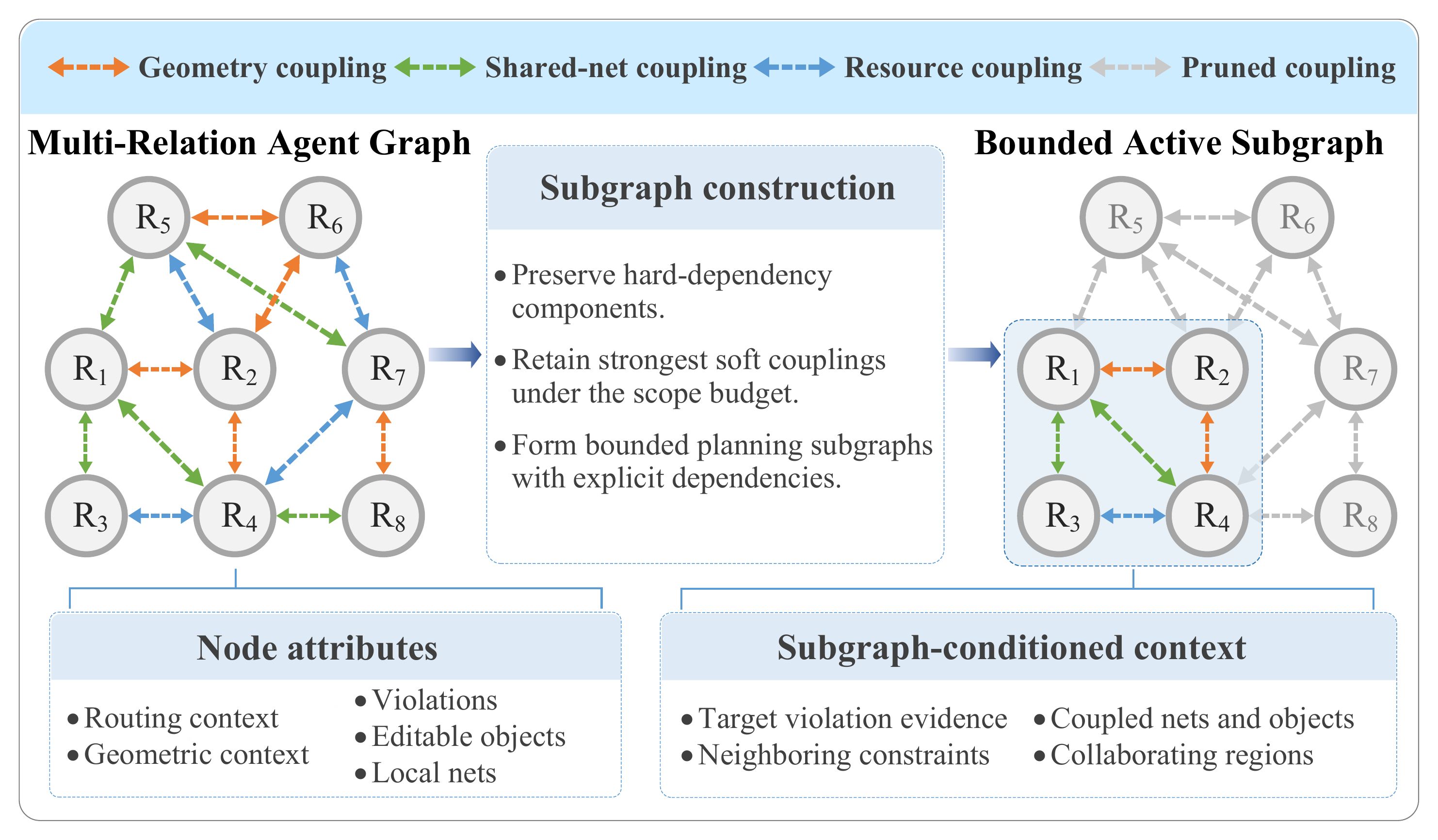}
    \caption{Graph State for dependency-aware region organization.}
    \label{fig:graph state}
\end{figure}

Graph State converts the physical-design state into the collaboration topology for repair agents (Fig.~\ref{fig:graph state}).
\revise{For each violation, a seed region covering its marker and involved objects is expanded by a rule-dependent spatial margin, termed an edit halo, reflecting the rule influence range and local geometry.}
Violations with overlapping edit halos or shared editable objects are grouped within region-size and context budgets so that each region $R_i$ carries its violations, geometric and routing context, editable objects, and connectivity evidence.

Given the region set $\mathcal{R}^{(t)}$ at repair step $t$, we construct
\begin{equation}
G_A^{(t)}
=
\left(\mathcal{R}^{(t)},E_A^{(t)}\right),
\qquad
E_A^{(t)}
=
E_{\mathrm{geo}}^{(t)}
\cup E_{\mathrm{net}}^{(t)}
\cup E_{\mathrm{res}}^{(t)},
\label{eq:agent_graph}
\end{equation}
\revise{where $E_A^{(t)}$ is the edge set, and $E_{\mathrm{geo}}^{(t)}$, $E_{\mathrm{net}}^{(t)}$, and $E_{\mathrm{res}}^{(t)}$ denote geometric, shared-net, and routing-resource edges, respectively.}
We omit $t$ below for the current step.
\revise{Geometric edges link regions with overlapping or adjacent edit halos or shared objects. Shared-net edges link regions on the same mapped net or connectivity component. Resource edges capture competition over discretized local routing-resource grid cells. Each edge $e_{ij}^{(m)}$ between $R_i$ and $R_j$ of type $m \in \{\mathrm{geo}, \mathrm{net}, \mathrm{res}\}$ carries a normalized strength $w_{ij}^{(m)} \in [0, 1]$ and supporting evidence. Shared editable objects and direct geometric or electrical dependencies form hard constraints $E_{\mathrm{hard}}$, while proximity and congestion couplings remain soft.}

\revise{To avoid unbounded context and communication across the full layout,} we construct bounded active subgraphs that preserve all hard edges \revise{in $E_{\mathrm{hard}}$} and admit top-ranked soft edges within the scope budget. Let $E_A'$ denote the retained edge set. For every \revise{planning} subgraph $S_k$,
\begin{equation}
E_{\mathrm{hard}}
\subseteq E_A'
\subseteq E_A,
\qquad
|\mathcal{R}(S_k)|\le M,
\label{eq:subgraph_bound}
\end{equation}
where $\mathcal{R}(S_k)$ is the region set in $S_k$ and $M$ is the maximum number of regions per \revise{planning subgraph}. If a hard-dependency component exceeds $M$, it is split into multiple bounded \revise{subgraphs} while retaining cross-boundary dependencies. Gray edges in Fig.~\ref{fig:graph state} show pruned couplings.

Within an active subgraph, communication is guided by edge types rather than unrestricted broadcast. A first round exchanges shared objects, topology requirements, and resource overlap, and a second round shares provisional repair intents so coupled agents can revise incompatible plans. After each committed repair, affected regions and edges are rebuilt from the updated layout so $G_A$ tracks the evolving design state.

\begin{figure*}[t]
    \centering
    \resizebox{1.0\linewidth}{!}{\subfloat[Graph experience]{
        \centering
        \includegraphics[height=0.201\linewidth]{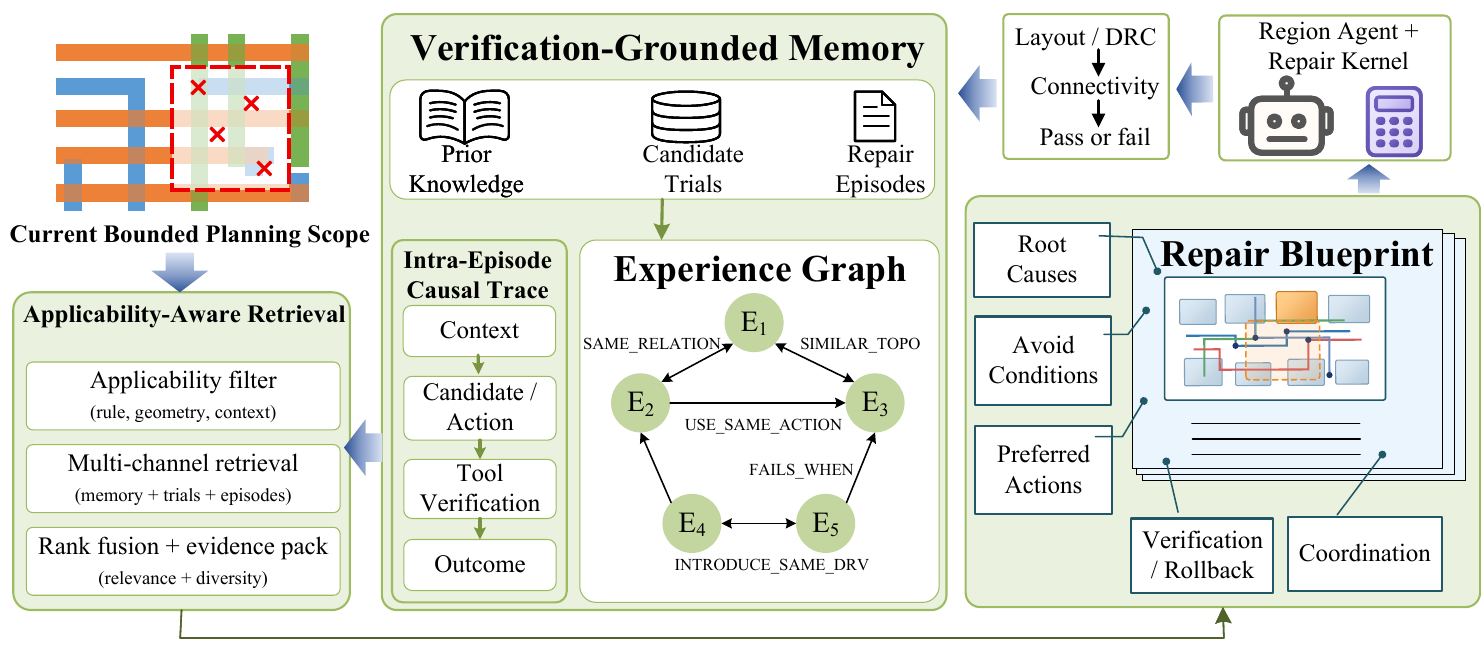}
        \label{fig:bar2}
    }\hspace{0.01\linewidth}%
    \subfloat[Graph action]{
        \centering
        \includegraphics[height=0.201\linewidth]{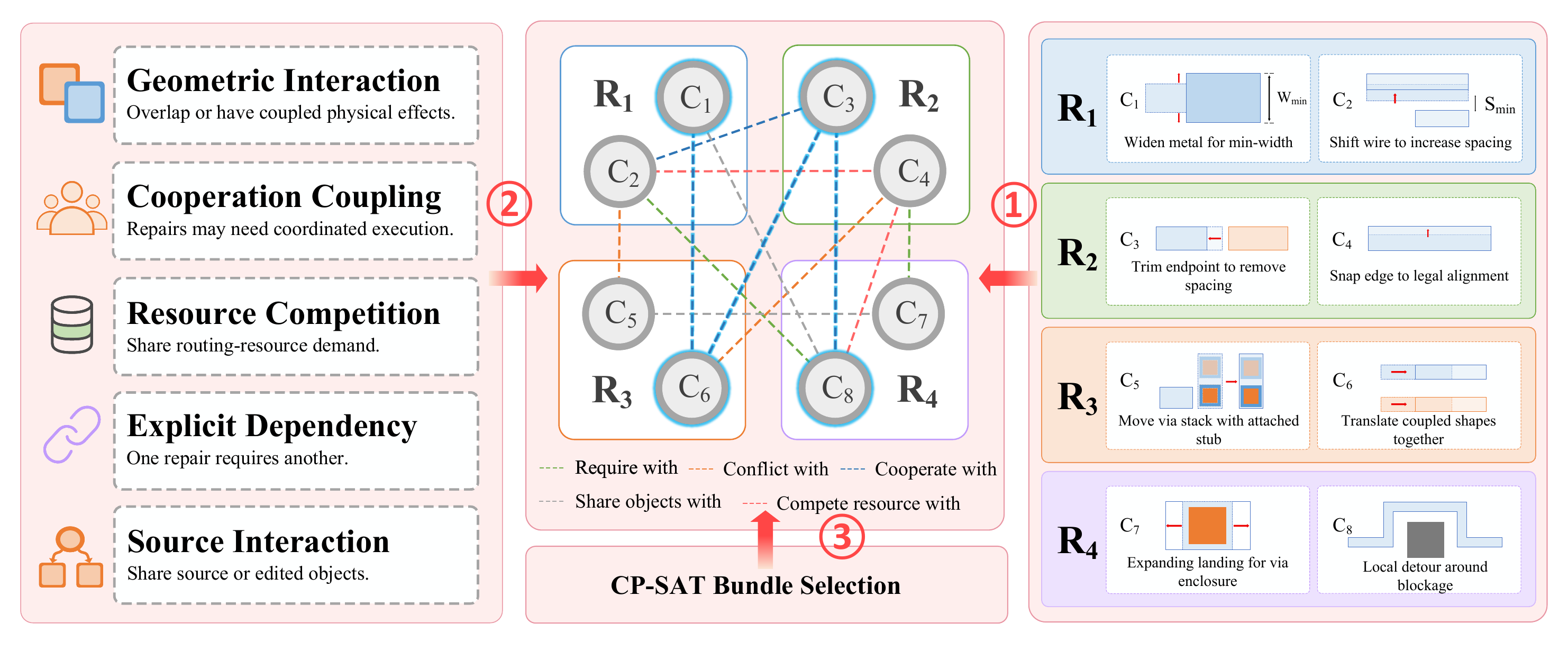}
        \label{fig:bar1}
    }}
    
    \caption{Illustration of (a) Graph Experience for applicability-aware repair knowledge retrieval and (b) Graph Action for candidate compatibility modeling and joint repair selection.}
    \label{fig:bar}
\end{figure*}

\subsection{Graph Experience}
\label{sec:graph_experience}

Graph Experience provides context-specific guidance to each bounded planning subgraph (Fig.~\ref{fig:bar2}). It organizes curated prior knowledge, tool-verified candidate trials, and repair episodes as a graph $G_E=(V_E,E_E)$, where $V_E$ stores these records with their causal traces from context and action to DRC and connectivity outcomes, and $E_E$ encodes typed relations such as similar topology, shared actions, recurring failures, and joint-repair dependencies. \revise{Each design initializes $G_E$ from the same read-only prior knowledge base and independently accumulates online trials and episodes within its own run, without transferring learned episodes across designs.}

For subgraph $S_k$, we form a query $q_k$ from its rule and layer composition, local geometry, dependency structure, available DOFs, and recent failures. \revise{Records are first filtered into an applicable set $\mathcal{E}_k$ by physical applicability rather than textual similarity alone:}
\begin{equation}
\mathcal{E}_k
=
\left\{
e\in V_E
\mid
\operatorname{App}(e,q_k)
\neq \mathrm{inapplicable}
\right\},
\label{eq:applicable_experience}
\end{equation}
where $\operatorname{App}(e,q_k)$ \revise{classifies record $e$ as applicable, conditionally applicable, or inapplicable under $q_k$ based on rule, layer, and geometric compatibility.} Remaining records are ranked across multiple channels (rule context, geometry, graph topology, failure history, prior knowledge, and verified trials) and combined via \revise{reciprocal rank fusion (RRF) into a relevance score}
\begin{equation}
s_{\mathrm{RRF}}(e\mid q_k)
=
\sum_{\ell\in\mathcal{H}}
\frac{\alpha_\ell}
{k_0+\operatorname{rank}_{\ell}(e)},
\label{eq:experience_rrf}
\end{equation}
where $\mathcal{H}$ is the channel set, $\alpha_\ell$ is the weight of channel $\ell$, $\operatorname{rank}_\ell(e)$ is the rank of $e$ in channel $\ell$, and $k_0$ is the RRF smoothing constant. Top seeds are expanded along typed edges in $E_E$ to surface contrastive failures, alternative actions, and coordination precedents.

Retrieved evidence is condensed into a \revise{symbolic} repair blueprint summarizing root causes, preferred actions, conditions to avoid, coordination cues, and verification guidance. Rather than replaying historical coordinates, the blueprint guides the LLM planner, and new verified trials and outcomes are written back to $G_E$ for subsequent subgraphs \revise{within the same run}.

\begin{table*}[t]
    \centering
    \caption{Overall DRC repair results on the DAC26 block-level benchmark.
    ``DRV'' denotes the number of remaining design rule violations after repair,
    ``Red.'' denotes the reduction relative to the initial DRV count,
    and ``Cost'' denotes the LLM inference cost in dollars.
    Our results are highlighted in bold.}
    \label{tab:overall_drc}
    \small
    \setlength{\tabcolsep}{2.3pt}
    \renewcommand{\arraystretch}{1.08}

    \begin{tabular}{|c|c|ccc|ccc|ccc|ccc|ccc|}
    \hline

    \multirow{2}{*}{Design}
    & \multirow{2}{*}{Initial}

    & \multicolumn{3}{c|}{EvoDRC~\cite{evodrc}}
    & \multicolumn{3}{c|}{w/o Graph State}
    & \multicolumn{3}{c|}{w/o Graph Action}
    & \multicolumn{3}{c|}{w/o Graph Experience}
    & \multicolumn{3}{c|}{\revise{\textbf{Ours (DeepSeek)}}}
    \\

    \cline{3-17}

    &
    & DRV & Red.(\%) & Cost(\$)
    & DRV & Red.(\%) & Cost(\$)
    & DRV & Red.(\%) & Cost(\$)
    & DRV & Red.(\%) & Cost(\$)
    & DRV & Red.(\%) & Cost(\$)
    \\

    \hline\hline

    Block1
    &244

    &109&55.3&167.76
    &118&51.6&6.9
    &132&45.9&5.2
    &74&69.7&7.6
    &\textbf{61}&\textbf{75.0}&\textbf{8.38}
    \\

    Block2
    &68

    &8&88.2&126.63
    &32&52.9&1.1
    &39&42.6&0.8
    &23&66.2&1.3
    &\textbf{2}&\textbf{97.1}&\textbf{1.37}
    \\

    Block3
    &89

    &0&100.0&65.79
    &31&65.2&2.1
    &39&56.2&1.6
    &28&68.5&2.3
    &\textbf{0}&\textbf{100.0}&\textbf{2.65}
    \\

    Block4
    &147

    &22&85.0&123.76
    &47&68.0&4.5
    &58&60.5&3.5
    &35&76.2&5.0
    &\textbf{13}&\textbf{91.2}&\textbf{5.69}
    \\

    Block5
    &68

    &0&100.0&84.14
    &31&54.4&1.0
    &37&45.6&0.7
    &23&66.2&1.2
    &\textbf{0}&\textbf{100.0}&\textbf{1.36}
    \\

    Block6
    &247

    &18&92.7&125.26
    &88&64.4&7.0
    &101&59.1&5.8
    &67&72.9&7.8
    &\textbf{5}&\textbf{98.0}&\textbf{8.88}
    \\

    Block7
    &765

    &275&64.1&458.89
    &330&56.9&18.5
    &385&49.7&15.2
    &235&69.3&21.0
    &\textbf{65}&\textbf{91.5}&\textbf{23.5}
    \\

    \hline\hline

    Overall
    &1,628

    &432&73.5&1152.23

    &677&58.4&41.1

    &791&51.4&33.0

    &485&70.2&46.2

    &\textbf{146}&\textbf{91.0}&\textbf{51.8}

    \\

    \hline

    \end{tabular}
\end{table*}

\begin{table*}[t] 
    \centering 
    \caption{DRC repair results on four synthesized designs (Synth1--Synth4) 
    with different LLM backbones, including a commercial \textbf{DeepSeek} model and 
an \textbf{open-source Qwen} model deployed locally.
    ``DRV'' denotes the remaining design rule violations after repair, 
    and ``Red.'' denotes the reduction relative to the initial DRV count.} 
    \label{tab:llm_backbone} 
    \small 
    \setlength{\tabcolsep}{3pt} 
    \renewcommand{\arraystretch}{1.1} 
 
    \begin{tabular}{|c|cccc|cc|cc|cc|cc|} 
    \hline 
 
    \multirow{2}{*}{Design} 
    & \multicolumn{4}{c|}{Design Characteristics} 
 
    & \multicolumn{2}{c|}{EvoDRC (DeepSeek)} 
    & \multicolumn{2}{c|}{EvoDRC (Qwen)} 
    & \multicolumn{2}{c|}{\textbf{Ours (DeepSeek)}} 
    & \multicolumn{2}{c|}{\textbf{Ours (Qwen)}} 
    \\ 
 
    \cline{2-5} 
    \cline{6-13} 
 
    & 
    \#Insts. 
    & Nets 
    & Die Area ($\mu m^2$) 
    & Initial 
     
    & DRV & Red. (\%) 
    & DRV & Red. (\%) 
    & DRV & Red. (\%) 
    & DRV & Red. (\%) 
    \\ 
 
    \hline\hline

    Synth1 
    &286
    &240
    &229.23
    &364
 
    &342&6.0 
    &360&1.1 
    &\textbf{95}&\textbf{73.9} 
    &121&66.8 
    \\

    Synth2 
    &310
    &202
    &244.86
    &398
 
    &365&8.3 
    &371&6.8 
    &\textbf{108}&\textbf{72.9} 
    &138&65.3 
    \\

    Synth3 
    &321
    &243
    &402.20
    &345
 
    &318&7.8 
    &340&1.4 
    &\textbf{92}&\textbf{73.3} 
    &134&61.2 
    \\

    Synth4 
    &456
    &372
    &841.92
    &336
 
    &309&8.0 
    &311&7.4 
    &\textbf{84}&\textbf{75.0} 
    &126&62.5 
    \\

    \hline\hline

    Overall
    &1373
    &1057
    &1718.21
    &1443
 
    &1334&7.6 
    &1382&4.2 
    &\textbf{379}&\textbf{73.7} 
    &519&64.0 
    \\

    \hline 
 
    \end{tabular} 
\end{table*}

\subsection{Region Repair Engine}
\label{sec:repair_kernel}
\revise{The Region Repair Engine decouples symbolic repair reasoning from coordinate-level geometry synthesis in three stages.}

\noindent \textbf{Physical Context.}
For each region $R_i$, \revise{the engine extracts} the target violation, local geometry, net connectivity, neighboring constraints \revise{from $G_A$}, and editable repair DOFs.

\noindent \textbf{LLM Planner.}
Given this context, the repair blueprint \revise{from $G_E$}, and \revise{fixed initial} layer-wise guidance distilled from EvoDRC~\cite{evodrc}, the LLM planner produces a symbolic plan $p_i$ specifying the repair strategy, \revise{target shapes,} and legal DOFs, leaving exact coordinates to deterministic execution.

\noindent \textbf{Repair Kernel.}
Given a target violation $v_i$, the kernel \revise{builds a rule witness $W_i$ linking the marker to its participating shapes, offending geometric relation, current measurement, and connectivity context. From $W_i$, it constructs a repair scene $\mathcal{S}^{\mathrm{rep}}_i$ encoding editable shapes, hierarchy mappings, the manufacturing grid, and the edit halo, derives the legal DOF set $\mathcal{D}_i$, and invokes a deterministic geometry solver:}
\begin{equation}
W_i \rightarrow \mathcal{S}^{\mathrm{rep}}_i
\rightarrow \mathcal{D}_i \xrightarrow{\,p_i\,} z_i^{*},
\label{eq:repair_kernel_pipeline}
\end{equation}
where $z_i^{*}$ is the exact \revise{on-grid realization}.
For plan $p_i$ with legal on-grid assignment set $\mathcal{F}_i(p_i)$, the solver computes
\begin{equation}
z_i^{*}=
\operatorname*{arg\,min}_{z\in\mathcal{F}_i(p_i)}^{\mathrm{lex}}
\left(
N_{\mathrm{obj}}(z),
N_{\mathrm{op}}(z),
\Delta(z),
A_{\mathrm{add}}(z)
\right),
\label{eq:geometry_solver}
\end{equation}
where \revise{$\operatorname*{arg\,min}^{\mathrm{lex}}$ denotes lexicographic minimization over assignment $z$, prioritizing} modified objects $N_{\mathrm{obj}}$, edit operations $N_{\mathrm{op}}$, displacement $\Delta$, and added metal area $A_{\mathrm{add}}$ to favor the least-disruptive edit under rule, grid, locality, and \revise{hierarchical edit-permission constraints preventing unintended global edits to shared cell definitions. Each candidate is verified on an isolated full-layout copy by DRC and connectivity tools, and only verified candidates enter Graph Action.}

\begin{figure*}[t]
    \centering
    \includegraphics[width=0.95\linewidth]{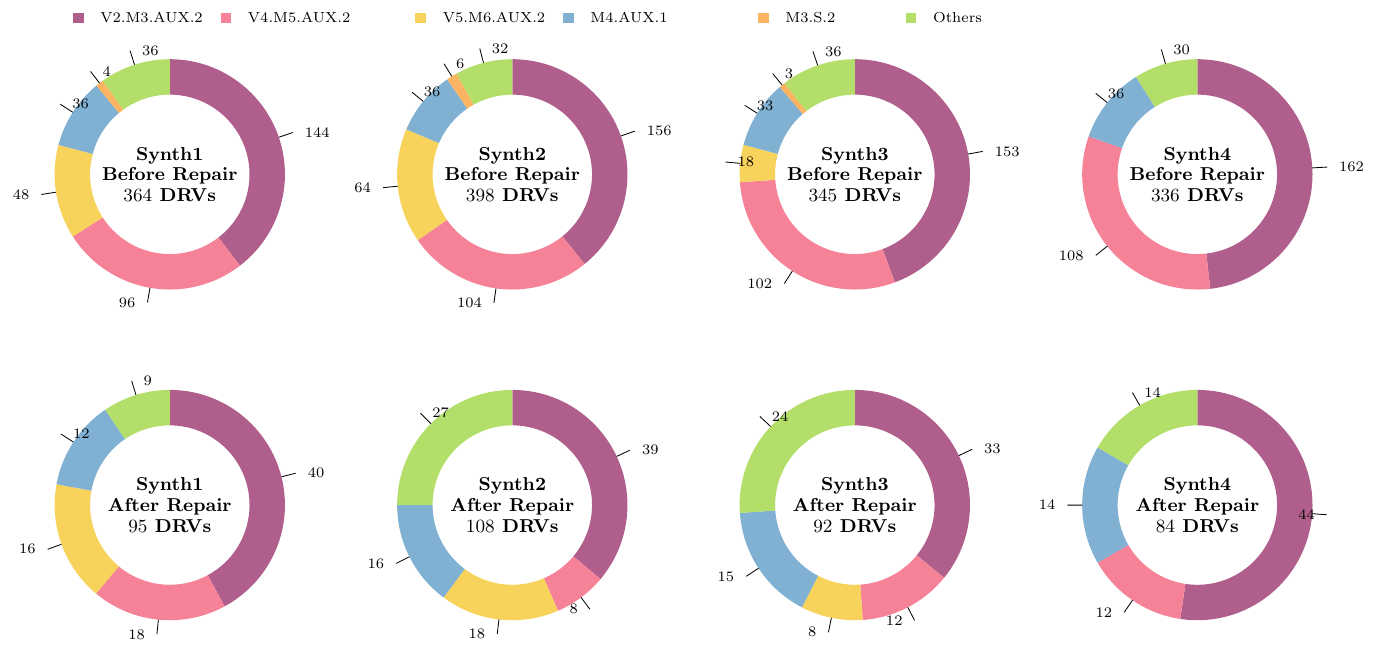}
\caption{DRC violation distribution before and after repair for Synth1--Synth4.
Five major \revise{ASAP7 design} rules (\texttt{V2.M3.AUX.2}, \texttt{V4.M5.AUX.2}, \texttt{V5.M6.AUX.2},
\texttt{M4.AUX.1}, and \texttt{M3.S.2}) are shown explicitly, while minor rules
(\texttt{M2.S.7}, \texttt{M4.AUX.2}, \texttt{M4.S.5},
\texttt{M5.AUX.1}, \texttt{M6.AUX.1}, and \texttt{M4.S.4})
are merged into ``Others''.
}
    \label{fig:before-after}
\end{figure*}

\subsection{Graph Action}
\label{sec:graph_action}

Graph Action converts individually valid region candidates into a jointly feasible repair bundle. For active subgraph $S_k$, let $\mathcal{C}_i$ be the \revise{verified} candidates for region $R_i$, including a \revise{no-operation (\textsc{no-op})} option \revise{leaving $R_i$ unchanged}. As shown in Fig.~\ref{fig:bar1}, we build a candidate compatibility graph
\begin{equation}
G_C^{(k)}=(\mathcal{C}_k,E_C^{(k)}),\qquad
\mathcal{C}\revise{_k}=\bigcup_{R_i\in\mathcal{R}(S_k)}\mathcal{C}_i,
\label{eq:candidate_graph}
\end{equation}
where \revise{node set $\mathcal{C}_k$ collects all candidates in $S_k$ and typed edge set $E_C^{(k)}$ encodes} pairwise interactions: overlapping geometric effects, \revise{shared-object edits on a common shape or shared cell definition}, shared routing-resource demand, explicit dependencies requiring another edit, and cooperation couplings for joint verification. Incompatible edits, destructive shared-object updates, and over-capacity claims form hard conflicts, whereas unresolved soft couplings are retained for joint verification.

We formulate bundle selection as a CP-SAT problem with binary variables $x_c\in\{0,1\}$ for each $c\in\mathcal{C}\revise{_k}$, \revise{forming decision vector $\mathbf{x}=\{x_c\}_{c\in\mathcal{C}_k}$.} The principal constraints are
\begin{align}
\sum_{c\in\mathcal{C}_i} x_c &= 1,
&& \forall \revise{R_i \in \mathcal{R}(S_k)},
\label{eq:cp_sat_region}\\
x_a+x_b &\leq 1,
&& (a,b)\in E_{\mathrm{conf}},
\label{eq:cp_sat_conflict}\\
x_a &\leq x_b,
&& (a,b)\in E_{\mathrm{req}},
\label{eq:cp_sat_require}\\
\sum_{c\in\mathcal{C}_k} q_{cr}x_c &\leq B_r,
&& \forall r,
\label{eq:cp_sat_resource}
\end{align}
where Eq.~\eqref{eq:cp_sat_region} selects one option per region, Eqs.~\eqref{eq:cp_sat_conflict}--\eqref{eq:cp_sat_require} enforce hard conflict edges $E_{\mathrm{conf}} \subseteq E_C^{(k)}$ and directed requirement edges $E_{\mathrm{req}} \subseteq E_C^{(k)}$ from requiring candidate $a$ to required candidate $b$, and Eq.~\eqref{eq:cp_sat_resource} caps total demand $q_{cr}$ on each \revise{shared} routing resource $r$ by its capacity $B_r$. \revise{Any bundle $B_{\mathrm{failed}}$ that fails joint verification is excluded during re-solving by a no-good constraint $\sum_{c\in B_{\mathrm{failed}}} x_c \le |B_{\mathrm{failed}}|-1$.}

Rather than combining heterogeneous signals into a single weighted sum, the coordinator \revise{lexicographically maximizes}
\begin{equation}
\underset{\revise{\mathbf{x}}}{\operatorname{lex\,max}}\;
\left(
V_{\mathrm{tool}}(\revise{\mathbf{x}}),
V_{\mathrm{proof}}(\revise{\mathbf{x}}),
-D(\revise{\mathbf{x}}),
Q(\revise{\mathbf{x}})
\right),
\label{eq:cp_sat_objective}
\end{equation}
where $V_{\mathrm{tool}}(\revise{\mathbf{x}})$ \revise{counts unique current violations removed according to isolated verification without double counting}, $V_{\mathrm{proof}}(\revise{\mathbf{x}})$ denotes \revise{additional rule-level deterministically certified} coverage when available, $D(\revise{\mathbf{x}})$ measures \revise{cumulative} layout disturbance, and $Q(\revise{\mathbf{x}})$ aggregates evidence quality \revise{from verification status, experience support, and planner confidence}.
\revise{Because CP-SAT only enforces explicitly modeled pairwise and resource constraints, unmodeled multi-way physical interactions may still occur when edits are combined. Therefore, every selected bundle is applied to a full-layout copy and jointly verified with KLayout DRC and connectivity checking before commitment. A bundle is committed atomically if and only if full-layout verification confirms preserved circuit connectivity, removal of at least one current violation, and zero newly introduced violations, strictly guaranteeing the global feasibility of every committed layout update and monotonic DRV reduction. Otherwise, the bundle is rejected, the layout remains unchanged, a no-good constraint is added for re-solving within the planning budget, and the failure is recorded in $G_E$.}

\section{Experiments}
\label{sec:experiments}

\subsection{Experimental Setup}
\label{sec:experimental_setup}

We evaluate DRC Agent on two sets of \revise{block-level designs in the 7-nm ASAP7 process design kit (PDK)~\cite{clark2016asap7}.}
Block1--Block7 are the native block cases from the DAC26 DRC Benchmark~\cite{dac26drcbenchmark}, while Synth1--Synth4 are derived by translating and reassembling two Block1 tiles, two Block6 tiles, three Block4 tiles, and six Block3 tiles, respectively, under the same ASAP7 rule deck.
All results in Tables~\ref{tab:overall_drc} and~\ref{tab:llm_backbone} are reported after five repair iterations.

Table~\ref{tab:overall_drc} \revise{evaluates our full framework using DeepSeek-V4-Flash~\cite{deepseekv4}, denoted as Ours (DeepSeek), alongside} three ablations \revise{on the same backbone}.
\emph{w/o Graph State} removes the geometry, shared-net, and resource edges from the agent dependency graph, so each region plans independently without communication.
\emph{w/o Graph Action} removes the candidate compatibility graph, so candidate compatibility is not explicitly modeled during joint selection.
\emph{w/o Graph Experience} disables the repair experience graph and provides no repair blueprint.
\revise{For the experience-memory protocol, all native blocks (Block1--Block7) and synthesized designs (Synth1--Synth4) branch $G_E$ from the same read-only prior knowledge base and independently accumulate online trials and episodes within each design's own run, with no online experience transferred across designs or reused from Block1--Block7 on Synth1--Synth4. The static initial layer-wise skills~\cite{evodrc} are supplied separately to the LLM planner alongside the repair blueprint rather than stored in $G_E$.}
Table~\ref{tab:llm_backbone} further evaluates backbone portability using DeepSeek-V4-Flash~\cite{deepseekv4} and a locally deployed open-source Qwen3.8-27B~\cite{qwen38_27b} model.
\revise{Our reported LLM inference cost in Table~\ref{tab:overall_drc} is computed from cumulative cache-hit input, cache-miss input, and output tokens across all LLM calls per design using the official DeepSeek-V4-Flash API pricing (\$0.007, \$0.22, and \$0.66 per million tokens for cache-hit input, cache-miss input, and output during off-peak hours, and \$0.014, \$0.44, and \$1.32 during peak hours), whereas the EvoDRC costs are cited from its original evaluation~\cite{evodrc}.}
All DRC \revise{verifications} are performed with KLayout 0.30.1~\cite{klayout0301}, and 
we use the official DAC26 benchmark evaluator for connectivity verification. 

\subsection{DAC26 Block-Level Benchmark}
\label{sec:dac26_results}

As shown in Table~\ref{tab:overall_drc}, \revise{Ours (DeepSeek)} reduces the 1,628 initial DRVs to 146, achieving a 91.0\% reduction, compared with 432 residual DRVs and 73.5\% reduction for EvoDRC~\cite{evodrc}.
Ours reaches complete closure on Block3 and Block5 and leaves fewer DRVs on every other block, showing consistently higher repaired-layout quality.
Meanwhile, the reported LLM inference cost decreases from \$1,152.23 to \$51.8, more than $22\times$ lower.
This efficiency mainly comes from the division of labor between the LLM planner and the repair kernel: the LLM makes symbolic repair decisions, while exact geometric search and realization are performed deterministically, substantially reducing repeated coordinate-level LLM reasoning.

The ablations further show that all three graph modules contribute to closure.
Removing Graph State, Graph Action, and Graph Experience reduces the overall repair rate to 58.4\%, 51.4\%, and 70.2\%, respectively.
The largest degradation without Graph Action confirms the importance of explicitly modeling interactions among individually feasible candidates.
Graph State enables coordination across physically coupled regions, while Graph Experience improves planning through context-compatible successful and failed repair evidence.
The modest cost reductions of the ablated variants therefore come at the expense of substantially more residual DRVs.

\subsection{Synthesized Designs}
\label{sec:synth_results}

Table~\ref{tab:llm_backbone} shows a large performance gap under both LLM backbones.
With DeepSeek, Ours achieves a 73.7\% overall reduction, compared with 7.6\% for EvoDRC\revise{. With} Qwen, the corresponding reductions are 64.0\% and 4.2\%.
Although backbone capability still affects repair quality, our framework retains substantial effectiveness after replacing DeepSeek with the locally deployed open-source Qwen model.
This backbone flexibility is particularly important for practical deployment, where local open-source models can reduce dependence on proprietary LLM services and better accommodate data-privacy constraints. 
Performance also remains stable across design scales.
With DeepSeek, our DRV reduction ranges from 72.9\% to 75.0\% across Synth1--Synth4, although the number of instances increases from 286 to 456 and the die area grows from 229.23 to 841.92~$\mu\mathrm{m}^2$.
This consistency indicates that graph-based coordination can maintain repair effectiveness as the design scale increases.

Fig.~\ref{fig:before-after} further reveals rule-dependent repair behavior.
\revise{The metal-spacing rule} M3.S.2 is completely removed across all four designs, while \revise{the via-metal auxiliary rule} V4.M5.AUX.2 decreases from 410 to 50 DRVs.
By contrast, V2.M3.AUX.2, V5.M6.AUX.2, and M4.AUX.1 retain 156, 42, and 57 DRVs, respectively.
M3.S.2 typically exposes a direct spacing deficit with a simple displacement DOF, which is well suited to deterministic geometric solving.
The remaining auxiliary rules more often involve coupled metal--via boundaries, multi-object modifications, or secondary-rule interactions.
These cases place greater demands on both cross-region coordination and the repair kernel, since a valid repair must simultaneously preserve several physical relations.
\section{Conclusion}
\label{sec:conclusion}

\revise{This work presents a physics-grounded graph-agent framework for coordinated block-level DRC closure, integrating Graph State for dependency modeling, Graph Experience for verification-grounded knowledge reuse, Graph Action for compatible bundle selection with joint verification, and a Region Repair Engine pairing LLM symbolic planning with deterministic geometric execution. On the DAC26 block-level benchmark, our framework achieves a 91.0\% DRV reduction at substantially lower LLM inference cost than EvoDRC, while synthesized designs confirm consistent effectiveness across both commercial and local open-source LLM backbones. These results demonstrate reliable, connectivity-preserving automation for scalable post-route DRC closure.}

\clearpage
\bibliographystyle{IEEEtran}
\bibliography{ref/Top-sim,ref/drc}

\end{document}